\documentclass[aps,prd,twocolumn,superscriptaddress,floatfix]{revtex4-2}

\usepackage{amsmath}
\usepackage{amssymb}
\usepackage{graphicx} 
\usepackage{hyperref}
\usepackage{orcidlink}
\usepackage{xcolor}
\usepackage{comment}

\def\equationautorefname~#1\null{Eq.~(#1)\null}

\begin{document}
\raggedbottom 

\title{Remixing Quasi-Normal Modes: Exploring How Detector Calibration Errors Distort Black Hole Spectroscopy}

\author{J.~Sharkey~\orcidlink{0000-0002-6897-8457}}
    \email{j.sharkey.1@research.gla.ac.uk}
    \affiliation{Institute for Gravitational Research, University of Glasgow, Glasgow G12 8QQ, UK}

\author{J.~Veitch~\orcidlink{0000-0002-6508-0713}}
    \affiliation{Institute for Gravitational Research, University of Glasgow, Glasgow G12 8QQ, UK}

\author{C.~P.~L.~Berry~\orcidlink{0000-0003-3870-7215}}
    \affiliation{Institute for Gravitational Research, University of Glasgow, Glasgow G12 8QQ, UK}

\date{\today}


\begin{abstract}

Gravitational-wave detector calibration errors are a typically neglected source of systematic error in black hole spectroscopy and subsequent tests of general relativity. 
We investigate these systematic errors by exploring how calibration errors distort quasi-normal modes (QNMs) and bias the inference of their damping times and frequencies with \texttt{pyRing}.
To understand this bias, we develop a hierarchy of increasingly simplified models. 
Applying the Cutler--Vallisneri bias formula to the full \texttt{pyRing} waveform reproduces the biases obtained from full Bayesian inference, at a fraction of the computational cost.
Repeating this calculation with a single damped sinusoid representing the $(2,2,0)$ QNM recovers most of the bias, but the remaining waveform content must be included for quantitative accuracy.
Finally, a simple heuristic calculation explains the broad features of the bias, indicating that it is driven primarily by the frequency derivative of the calibration error near the QNM frequency.
We assess the impact of neglecting calibration errors on the \texttt{pyRing} analysis of GWTC-4.0. 
We find a typical bias in the frequency and damping time of the $(2,2,0)$ QNM of $5\%$ of the posterior standard deviation, with biases from individual events largely averaging out at the catalogue level. 
This confirms that calibration errors are currently a subdominant source of systematic error in black hole spectroscopy, and suggests roughly an order-of-magnitude increase in signal-to-noise ratio from GWTC-4.0 would be required before calibration errors become comparable to statistical errors.

\end{abstract}

\maketitle


\section{Introduction}
\label{sec:intro}

When two black holes coalesce, they leave behind an initially highly excited object that rapidly relaxes towards a stationary Kerr state---a process called ringdown~\cite{Teukolsky_1973_i, Bernard_1989, Price&Pullin_1994}. 
Black hole perturbation theory predicts that the dominant component of the resulting gravitational-wave (GW) emission consists of a superposition of damped sinusoids, or quasi-normal modes (QNMs)~\cite{Teukolsky_1973_ii, Starinets_2009, Berti_2026__from_theory_to_experiment, Carullo_2025__status_report}. 
The QNM spectrum of a Kerr black hole is uniquely determined by its mass and spin as a result of the no-hair theorem~\cite{Robinson_1975, Carter_1971, Hawking_1973, Berti_2006}.
Measurements of a remnant black hole's QNMs hence simultaneously measure its intrinsic physical properties and enable tests of general relativity (GR) and the Kerr solution in the strong-field regime~\cite{Detweiler_1980, Dreyer_2004, gw250114__follow_up_bh_spec, gwtc4_tgr_iii, gwtc5_tgr}. 
For example, one can test the no-hair theorem by checking the self-consistency of multiple QNMs, or use the corresponding measurements of the remnant black hole's mass and spin to test the Hawking area law~\cite{Carullo_2018, Isi_2019__150914_nht, Calderon_2021, Isi_2021, Correia_2024, gw150914_tgr}.

Black hole spectroscopy analyses typically use a Bayesian statistical framework to identify and measure QNMs in a ringdown GW signal~\cite{Carullo_2019__pyRing, Isi_2021__ringdown, Brito_2018, Ghosh_2021, Pompili_2025, Ma_2022, Ma_2023, Ma_2023__150914}. 
QNMs, in their simplest form, are characterised by an amplitude, phase, frequency and damping time. 
In practice, measurements of QNM frequencies and damping times have driven the majority of ringdown-based tests of GR to date, as they are typically better constrained by the data than the corresponding amplitudes and phases and have a simpler, more direct relationship with the physics of the remnant spacetime~\cite{gw150914_tgr, gwtc5_tgr, gwtc4_tgr_iii, gwtc3_tgr, gwtc2_tgr, Forteza_2023}. 
The dominant QNM is the $(\ell, m, n) = (2,2,0)$ mode because the quadrupolar emission geometry of the inspiral preferentially excites the $(\ell, m) = (2,2)$ modes, and among these, the fundamental $n = 0$ mode has the longest damping time~\cite{Dyer_2026, Kamaretsos_2012, Giesler_2019}.
Contemporary ringdown analyses often only include the $(2,2,0)$ mode due to a lack of statistical support for more complicated ringdown models (although the detectability of additional modes has historically been a contested topic~\cite{Cotesta_2022, Carullo_2019__pyRing, Isi_2019__150914_nht, Isi_2022, gw231123, Capano_2023, Siegel_2023, Siegel_2026}). 
Even when QNM fits include higher modes, the $(2,2,0)$ QNM will still carry most of the signal-to-noise ratio (SNR).
Hence, modern black hole spectroscopy analyses typically centre around measuring the frequency and damping time of the $(2,2,0)$ mode.

Over the course of its fourth observing run, O4, the LIGO--Virgo--KAGRA Collaboration (LVK) has detected several hundred binary black hole (BBH) coalescences using ground-based GW interferometers~\cite{gwtc4_into, gwtc4_methods, gwtc4_results, gwtc5_methods, gwtc5_results, observing_prospects_llr}. 
However, only a subset of these GW signals contain a ringdown with a suitable SNR for black hole spectroscopy.
The GWTC-4.0 release contains over $100$ confident BBH detections, while the corresponding \texttt{pyRing} analyses included a black hole spectroscopy analysis of $24$ events~\cite{pyring_code, gwtc4_results, gwtc4_tgr_iii, Carullo_2019__pyRing}. 
The GWTC-4.0 \texttt{pyRing} analysis constitutes one of the most extensive catalogue-level black hole spectroscopy analyses to date. 

However, robust black hole spectroscopy analyses and subsequent tests of GR must account for and minimise all possible sources of error in their measurements~\cite{Gupta_2024}. 
Measurements require well-calibrated uncertainties to accurately assess their precision and statistical consistency with physical predictions, whilst systematic errors should be subdominant to statistical errors to avoid biasing conclusions.
GW detectors require a calibration procedure to convert their digital readout to a physical strain measurement~\cite{ligo, virgo, kagra}; imperfections in this calibration procedure lead to a detector calibration error in the resulting strain measurements, resulting in a systematic error in subsequent analyses if unaccounted for~\cite{ligo_o4_performance, ligo_o4_calibration, virgo_o4_calibration, kagra_o4_calibration}. 
Previous work investigating the impact of calibration errors on full inspiral--merger--ringdown (IMR) parameter estimation (PE) has shown that their associated systematic errors are subdominant to other sources of error, like modelling systematic errors and detector noise~\cite{Vitale_2012, Payne_2020, Vitale_2021, Essick_2022, Yousuf_2023, Huang_2022, Wils_2026}.
The generalisation of this conclusion to black hole spectroscopy justifies why the impact of calibration errors on black hole spectroscopy has historically been largely neglected.
Yet, as the precision of black hole spectroscopy measurements increases with improving detector performance and model accuracy, the systematic error associated with calibration errors will become more significant in relative terms.
Eventually, the impact of calibration errors on black hole spectroscopy will need to be addressed. 
To that end, the recent analysis of the GW signal GW250207\_115645 (GW250207), which has a particularly anomalous calibration error, highlighted that the effect of calibration errors on black hole spectroscopy cannot always be neglected~\cite{astro_calib}.

Despite their potential relevance, the impact of calibration errors on black hole spectroscopy remains to be thoroughly understood. 
Two studies have explored the impact of calibration errors on frequency-domain black hole spectroscopy with the QNM rational filter (QNMRF)~\cite{Sinha_2025, Nathan_2026}.
These works first use a synthetic calibration model to explore the calibration accuracy requirements needed for precise black hole spectroscopy with current and future GW detectors, before developing a framework to properly account for calibration errors when using the QNMRF. 
Meanwhile, an extension of traditional frequency-domain calibration error marginalisation to the time domain has recently been developed and applied to time-domain black hole spectroscopy~\cite{Dzingeleski_2026}.
However, these works do not explore in detail the mechanism by which calibration errors interact with and distort ringdown signals. 

Given that modern black hole spectroscopy analyses centre around the frequency and damping time of the $(2,2,0)$ QNM, in this work, we focus on understanding how neglecting calibration errors biases the measurement of these quantities. 
After reviewing detector calibration errors and introducing some specific O4 calibration errors in \autoref{sec:calibration}, we will introduce the methods used here to investigate the bias caused by calibration errors in \autoref{sec:methods}.
Initially, we will use an injection study with \texttt{pyRing} to directly measure the bias caused by calibration errors in time-domain black hole spectroscopy. 
We will then explore the use of the Cutler--Vallisneri bias, a Fisher information matrix-based method, to reproduce these results and predict calibration-error-induced systematic errors without computationally expensive Bayesian inference. 
Finally, we will use a heuristic calculation to explore the underlying physics by which calibration errors distort QNMs.
In \autoref{sec:test_case_results}, we will use this methodology to investigate in detail how different aspects of two particularly extreme calibration errors interact with and distort QNMs. 
We will then investigate the impact of calibration errors on the GWTC-4.0 \texttt{pyRing} analysis in \autoref{sec:gwtc4_results}, before discussing our findings in \autoref{sec:discussion} and concluding with \autoref{sec:conclusion}.


\section{Detector Calibration Errors}
\label{sec:calibration}


\subsection{Introduction to Detector Calibration Errors}
\label{subsec:calibration_intro}

Ground-based GW detectors like LIGO \cite{ligo}, Virgo \cite{virgo}, and KAGRA \cite{kagra} are Fabry--Perot Michelson interferometers.
In principle, they detect passing GWs by detecting changes to the interferometer's interference pattern caused by differential changes in their arm lengths.
In practice, they are held at a fixed operating point near a dark fringe by a feedback control loop to optimise their sensitivity~\cite{Saulson_2017, Maggiore_2007, Freise_2010, Pitkin_2011}. 
The control loop's digital output is then used to reconstruct physical strain measurements using a calibration procedure, which in turn uses further measurements of the detector's operating conditions and a model of the detector's behaviour---both of which have an error associated with them~\cite{Sun_2021, Sun_2020, Cahillane_2017, Abbott_2017}.
Imperfections in this calibration procedure lead to a calibration error $\eta$ in the resulting strain measurements. 
This represents the ratio between the frequency-domain strain as measured by a perfectly calibrated detector $d_{\mathrm{true}}$ and the strain measured in practice $d_{\mathrm{obs}}$, 
\begin{equation}
    \label{eq:cal_error_def}
    \eta(f,t) = \frac{d_{\mathrm{true}}(f,t)}{d_{\mathrm{obs}}(f,t)},
\end{equation}
where $\eta$ is, in general, a function of frequency and time. 
During O4, in-situ measurements using photon calibrators were used to calibrate the measured strain and monitor the calibration error in real time; the timescale over which calibration errors evolve is typically many orders of magnitude longer than the duration of a BBH signal, meaning $\eta$ can be considered a function of frequency only~\cite{ligo_o4_performance, ligo_o4_calibration, virgo_o4_calibration, kagra_o4_calibration, ligo_o4_calibbration_tr, ligo_o1-3_calibbration_tr}.

When a GW signal is analysed, the calibration error in the observed strain is typically accounted for by applying the reciprocal of \autoref{eq:cal_error_def} to the waveform model,
\begin{equation}
    \label{eq:wf_with_cal_error}
    h_{\mathrm{cal}}(f; \boldsymbol{\theta}) = \frac{h(f; \boldsymbol{\theta})}{ \eta(f)} = \alpha(f)h(f; \boldsymbol{\theta}),
\end{equation}
where $h(f; \boldsymbol{\theta})$ is a frequency-domain waveform model that depends on parameters $\boldsymbol{\theta}$,  $h_{\mathrm{cal}}(f; \boldsymbol{\theta})$ is the corresponding modified waveform model accounting for the calibration error, and $\alpha$ is the reciprocal of $\eta$ \cite{gwtc4_methods, gwtc5_methods}.
Decomposing complex-valued $\alpha$ into an amplitude and a phase calibration error leaves,
\begin{equation}
    \label{eq:alpha_amp_and_phase_spline}
    \alpha(f) = [1 + \delta \mathcal{A}(f)]e^{i \delta \phi(f)},
\end{equation}
where $\delta \mathcal{A}(f)$ and $\delta \phi(f)$ are typically modelled as frequency-domain splines~\cite{RomeroShaw_2020, Farr_2014}.

In practice, the detector calibration error in a given signal is unknown; calibration procedures instead produce a probability distribution on the calibration error's spline parameters---a calibration error envelope~\cite{ligo_o4_performance, ligo_o4_calibration, virgo_o4_calibration, kagra_o4_calibration}.
A rigorous treatment of calibration errors during IMR PE will then marginalise over the corresponding calibration error envelope, thereby treating it as a nuisance parameter~\cite{gwtc5_methods, gwtc4_methods, Vitale_2021, Payne_2020, Essick_2022, Vitale_2012}.
This has two effects on the recovered posteriors.
First, from \autoref{eq:wf_with_cal_error}, applying a single, fixed calibration error introduces a systematic waveform distortion that causes PE to converge in a slightly different place, shifting the centre of the posteriors.
Second, marginalising over a calibration error envelope averages over the distortion associated with the individual calibration error curves within the envelope, broadening the posteriors.
Neglecting calibration errors can hence bias PE: the unaccounted for waveform distortion associated with the calibration error will manifest as an unmodelled component of the signal, resulting in a systematic error in the inferred parameters, whilst failing to account for the additional uncertainty in the calibration error itself results in artificially narrow posteriors.
However, previous work has established that calibration-error-induced systematic errors in IMR PE are subdominant to other sources of error, like modelling systematic errors and detector noise~\cite{Vitale_2012, Payne_2020, Vitale_2021, Essick_2022}.

Here, we focus on the calibration-error-induced systematic error in measurements of the frequency and damping time of the $(2,2,0)$ QNM arising from applying known detector calibration errors to a signal; for brevity, we refer to this as the calibration-induced systematic error.
Historically, calibration errors have been exclusively characterised and incorporated into analyses in the frequency domain \cite{RomeroShaw_2020, Farr_2014, gwtc4_methods, gwtc5_methods, Payne_2020, Essick_2022, Vitale_2012}. 
A purely time-domain treatment of calibration errors would be more appropriate for time-domain black hole spectroscopy, and recent work has extended existing calibration error frameworks to the time domain \cite{Dzingeleski_2026}.
However, we follow the more conventional approach and work with time-domain waveforms, but apply calibration errors to them in the frequency domain as in \autoref{eq:wf_with_cal_error} by Fourier transforming to the frequency domain and back.


\subsection{GW240925 and GW250207's Calibration Errors}
\label{subsec:calibration_test_cases}

\begin{figure}

    \includegraphics[width=\linewidth]{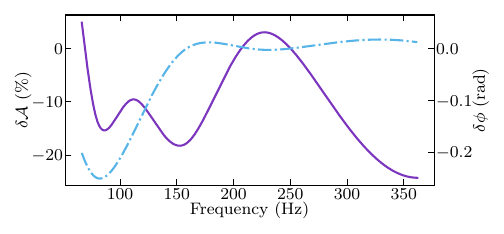}

    \includegraphics[width=\linewidth]{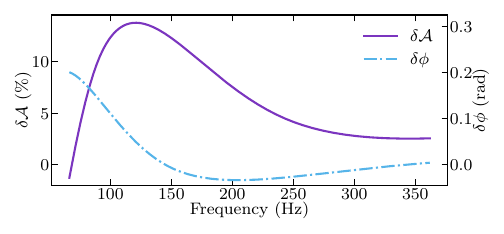}
    
    \caption{Amplitude and phase detector calibration errors based on those from LIGO Hanford during GW250207 (top) and GW240925 (bottom). 
    Both are median curves taken from the posteriors of full IMR PE~\cite{astro_calib, astro_calib_data_release}.
    The amplitude calibration error $\delta \mathcal{A}$ is shown by the solid purple line, and the phase calibration error $\delta \phi$ is shown by the blue dash-dotted line.
    } 
    \label{fig:astro_calib_curves}
\end{figure}

Two recently detected GW signals, GW240925\_005809 (GW240925) and GW250207, were observed while LIGO Hanford had atypical calibration errors~\cite{astro_calib}.
During GW240925, a procedural error at the Hanford detector led to an initial mischaracterisation of the calibration error---this was later corrected, enabling comparison of analyses with and without the miscalibration. 
During GW250207, Hanford was still stabilising, having only recently achieved a low-noise state, and had not yet entered observing mode; its real-time calibration monitoring infrastructure was not fully operational, leading to a large and uncertain calibration error.
However, for both signals, the combination of their high SNRs and reliably calibrated data from LIGO Livingston and Virgo enabled the astrophysical content of each signal to be used to infer the calibration error.
Example calibration errors based on the inferred errors associated with these signals are shown in \autoref{fig:astro_calib_curves}---both are median curves taken from the posteriors of full IMR PE~\cite{astro_calib, astro_calib_data_release}.

We use the calibration errors shown in \autoref{fig:astro_calib_curves} as physically motivated test cases.
We apply them to near-equal-mass, quasi-circular, aligned-spin ringdown waveforms (initially chosen to be similar to GW150914) with varying total masses to rescale the frequency of its QNM content.
For a ringdown-only waveform, rescaling the total mass of the system dilates the waveform in time, but otherwise keeps its morphology unchanged~\cite{Berti_2006, Setyawati_2019, Berti_2026__from_theory_to_experiment, Starinets_2009, Kokkotas&Schmidt_1999}. 
Hence, rescaling the total mass enables us to move the same ringdown-only waveform through the calibration errors shown in \autoref{fig:astro_calib_curves} and investigate how different features within these calibration errors interact with and distort the signal.
We will apply these calibration errors to both detectors for explanatory purposes to amplify their impact and isolate the effect of specific features within them on the injected signals---though note that, in practice, calibration errors in different detectors are independent of one another.


\subsection{GWTC-4.0}
\label{subsec:calibration_gwtc4}

The calibration errors shown in \autoref{fig:astro_calib_curves} are not representative of those typically observed under normal conditions, e.g., in GWTC-4.0~\cite{gwtc4_results}.
Hence, we also investigate the impact of neglecting calibration errors on the \texttt{pyRing} analysis of GWTC-4.0.
The LVK's detector calibration accuracy requirements are typically a maximum amplitude calibration error of $10\%$ and a maximum phase calibration error of $10^\circ$.
However, under normal conditions, as in GWTC-4.0, the maximum amplitude and phase calibration errors are usually comfortably below this~\cite{ligo_o4_performance, ligo_o4_calibration, virgo_o4_calibration, kagra_o4_calibration, ligo_o4_calibbration_tr, ligo_o1-3_calibbration_tr}.

\begin{figure}
    \includegraphics[width=0.5\textwidth]{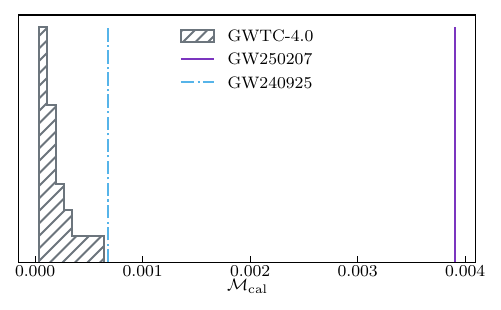}
    
    \caption{Histogram of the waveform mismatch, $\mathcal{M}_{\mathrm{cal}}$, caused by GWTC-4.0 events' maximum-likelihood detector calibration errors on their ringdown (grey) for the $24$ events analysed in the GWTC-4.0 \texttt{pyRing} analysis, compared to the waveform mismatch caused by a GW250207-like (purple, solid line) and a GW240925-like (blue, dash-dotted line) calibration error on a GW150914-like ringdown.}
    
    \label{fig:mismatch_histogram}
\end{figure}

To evaluate the relative impact of a calibration error $\alpha$ on a waveform $h$, we compute the waveform mismatch caused by the calibration error,
\begin{equation}
    \label{eq:cal_missmatch}
    \mathcal{M}_{\mathrm{cal}} = 1 - \frac{\langle h | \alpha h \rangle}{\sqrt{\langle h | h \rangle \langle \alpha h | \alpha h \rangle}},
\end{equation}
where $\langle \bf{\cdot} |\bf{\cdot} \rangle$ denotes a noise-weighted inner product in which the waveform $h(\boldsymbol{\theta})$ is projected onto each detector in the network in turn, and the resulting single-detector inner products are summed together~\cite{Owen_1995, Lindblom&Owen_2008, Veitch_2024_lrr}.
\autoref{fig:mismatch_histogram} shows the distribution of waveform mismatches of maximum-likelihood GWTC-4.0 calibration errors on their corresponding ringdown waveforms for the $24$ signals analysed in the GWTC-4.0 \texttt{pyRing} analysis~\cite{gwtc4_tgr_iii, gwtc4_data_release, gwtc4_open_data, gwtc4_into, gwtc4_methods, gwtc4_results}, and how this compares to the impact of the calibration errors from \autoref{fig:astro_calib_curves} on a GW150914-like ringdown. 
Note that, here and throughout this work, we use maximum-likelihood waveforms inferred with the \texttt{NRSur7dq4} waveform model if available; otherwise, we use the results from the \texttt{IMRPhenomXPHM\_SpinTaylor} waveform model~\cite{Varma_2019, Colleoni_2024, Garcia-Quiros_2020, Pratten_2021, Pratten_2020}.
The calibration errors from \autoref{fig:astro_calib_curves} are applied to both LIGO detectors. 
The mean $\mathcal{M}_{\mathrm{cal}}$ from the GWTC-4.0 histogram is $2.0 \times 10^{-4}$, and the maximum $\mathcal{M}_{\mathrm{cal}}$ is $6.4 \times 10^{-4}$.
GW240925's mismatch is just beyond the tail of the distribution of GWTC-4.0 calibration errors, with a $\mathcal{M}_{\mathrm{cal}}$ of $6.8 \times 10^{-4}$ when applied to a GW150914-like ringdown waveform.
Conversely, GW250207's mismatch is an order of magnitude larger than that from GWTC-4.0, with a $\mathcal{M}_{\mathrm{cal}}$ of $3.9 \times 10^{-3}$ when applied to a GW150914-like ringdown.

In general, the waveform mismatch associated with GW240925 and GW250207's calibration errors depends on the waveform they are applied to.
However, these results demonstrate that, whilst GW240925's calibration error is large, it is not far beyond the regime of a typical GWTC-4.0 calibration error.
Conversely, GW250207's calibration error is so extreme that it lies in a different regime.
Hence, the GW240925-like calibration error from \autoref{fig:astro_calib_curves} can be considered as a realistic worst-case scenario, whilst the GW250207-like calibration error should be considered as an extreme case.

\section{Methods}
\label{sec:methods}


\subsection{Bayesian Inference with pyRing}
\label{subsec:methods_pyRing}

First, we directly quantify the calibration-induced systematic error in measurements of the $(2,2,0)$ QNM using a conventional Bayesian inference driven black hole spectroscopy analysis with \texttt{pyRing}, which uses a time-domain likelihood formulation to fit a ringdown model to a post-merger BBH GW signal and infer a posterior distribution on the model's parameters~\cite{pyring_code, Carullo_2019__pyRing, DelPozzo&Nagar_2017, Isi_2021__ringdown}.
By comparing posteriors for the $(2,2,0)$ QNM's inferred frequency and damping time from data with and without calibration errors applied, we can directly calculate the bias caused by the calibration error.

We use the \texttt{KerrPostmerger} model within \texttt{pyRing}, which assumes a Kerr remnant and parametrises mode amplitudes as time-dependent phenomenological functions calibrated to numerical relativity (NR) simulations~\cite{Gennari_2024, gwtc4_tgr_iii}; it is built on the \texttt{TEOBPM} waveform model~\cite{DelPozzo&Nagar_2017, Damour&Nagar_2014, Nagar_2020, Nagar_2020_non_spinning}. 
Each mode included in the analysis is modelled as a fundamental $n=0$ QNM, multiplied by a phenomenological amplitude function.
By absorbing early-time deviations from fundamental QNMs into the phenomenological QNM amplitudes, waveform systematics from unmodelled parts of the signal are greatly reduced. 
The NR calibration defines the ringdown start time as the peak of the $(2,2)$ spherical multipole mode, which typically increases the SNR compared to damped-sinusoid Kerr fits, and reduces systematic bias from choosing an arbitrary ringdown start time.
The mode amplitudes are fully determined by the binary progenitor parameters inferred by the model. Hence each additional mode contributes only one free parameter: a phase.
Combined, these factors make the \texttt{KerrPostmerger} model more sensitive to the signal's content than simpler, purely QNM-based ringdown models. 
However, the NR fits are calibrated only to quasi-circular, aligned-spin systems; we therefore work exclusively with systems consistent with this configuration to avoid systematic biases from applying the model outside its calibrated regime.

Given that we expect calibration-induced systematic errors to be small, we analyse exclusively zero-noise waveform injections to isolate our measurements from the statistical scatter associated with stochastic noise fluctuations.
Signals are generated using the \texttt{KerrPostmerger} waveform model with the five most significant modes turned on---$(\ell, m) = (2,2)$, $(2,1)$, $(3,3)$, $(4,4)$, and $(5,5)$---to represent additional signal content beyond the dominant mode, and projected onto the two LIGO detectors using \texttt{bilby}~\cite{gwtc4_tgr_iii, Kamaretsos_2012, Berti_2007, Gennari_2024, Nagar_2020, ligo, Ashton_2018, bilby}.
We rescale the luminosity distances of all the waveforms so that their ringdown SNRs remain constant at $50$.
We then infer the signal properties using the \texttt{KerrPostmerger} model with just the $(2,2)$ mode included and Advanced LIGO design sensitivity PSDs~\cite{ligo, bilby_2221_aLIGO_psd}. 
This gives a posterior on the progenitor mass and spins and the phase of the $(2,2)$ mode, which we then convert to a corresponding posterior on the frequency $f_{220}$ and damping time $\tau_{220}$ of the $(2,2,0)$ QNM used internally within the model~\cite{Nagar_2020, Nagar_2020_non_spinning, JimenezForteza_2026}. 
We separately verified that there is no statistical support for including higher modes beyond the $(2,2)$ mode: the log Bayes factor for including one additional mode is statistically consistent with zero.
To determine the systematic error in the inferred frequency and damping time of the $(2,2,0)$ QNM caused by applying a given detector calibration error, we calculate the difference in the means of the posteriors of these quantities between \texttt{pyRing} runs with and without the calibration error applied.

We mirror the \texttt{pyRing} settings used in the \texttt{pyRing} analysis of GWTC-4.0~\cite{gwtc4_tgr_iii}.
The start time and sky localisation are fixed to the values used to generate the injections.
However, as a more computationally efficient alternative to a traditional sampler, we use \texttt{nessai}, a machine-learning-augmented nested sampling algorithm \cite{Williams_2021}.
During sampling, \texttt{nessai} periodically trains a normalising flow on the current set of live points to learn their distribution within the iso-likelihood contour; this enables \texttt{nessai} to generate new live points and explore the constrained prior more efficiently than a traditional nested sampling algorithm. 
The existing reparametrisation infrastructure within \texttt{nessai} enables us to further improve sampling efficiency.
The component masses are reparametrised as the total mass and mass ratio.
Each mode phase $\phi_{\ell m}$ is replaced by $\Delta\phi_{\ell m} = \phi_{\ell m} + 2\,\mathrm{sgn}(\cos\iota) \psi$, which mitigates the degeneracy between the mode phases and the polarisation angle $\psi$; $\Delta\phi_{\ell m}$ is then paired with an auxiliary radial coordinate and mapped to Cartesian coordinates \cite{Williams_2021, Ashton_2022, Veitch_2014, Ashton&Talbot_2021}.


\subsection{Cutler--Vallisneri Bias}
\label{subsec:methods_cv_bias}

Using Bayesian inference to explore how detector calibration errors distort ringdown signals is computationally expensive. 
Yet the corresponding calibration-induced systematic errors on the inferred parameters are expected to be relatively small.
Here, we explore the use of the linear signal approximation (LSA) as a tool for estimating calibration-induced systematic errors in measurements of QNMs without running full inference~\cite{Cutler&Vallisneri_2007, Flanagan&Hughes_1998, Cutler&Flanagan_1994}.
Conceptually, LSA methods apply a linear expansion of a waveform model to approximate the corresponding log-likelihood around its maximum, reducing the likelihood to a multivariate Gaussian in the signal model's parameters.
As such, the LSA is only formally valid in the high-SNR limit~\cite{Vallisneri_2008}; however, beyond this, it can remain reliable for approximating sufficiently small effects since any likelihood is locally Gaussian when examined on a small enough scale.
To that end, existing literature has already demonstrated that the LSA is a powerful tool for calculating systematic biases~\cite{Volkel_2025, Dhani_2025, Kapil_2024}.
Here, we apply a Fisher information matrix (FIM) based method to estimate the calibration-induced systematic errors, which we refer to as the Cutler--Vallisneri bias (CVB) formula after \citet{Cutler&Vallisneri_2007}.

For a waveform model $h(\boldsymbol{\theta})$ with parameters $\boldsymbol{\theta} = \{ \theta_{i}\}$, the FIM $\boldsymbol{\Gamma}$ is
\begin{equation}
    \label{eq:FIM}
    \Gamma_{ij} = \left\langle \partial_{\theta_i}h \mid \partial_{\theta_j}h \right\rangle,
\end{equation}
where $\langle \bf{\cdot} |\bf{\cdot} \rangle$ denotes a noise-weighted signal inner product as in \autoref{eq:cal_missmatch}.
In the high-SNR limit, the covariance matrix between the parameters $\{ \theta_{i}\}$ is approximately equal to the inverse Fisher information matrix; this is equivalent to the Laplace approximation of the likelihood. 
The CVB formula~\cite{Cutler&Vallisneri_2007} uses the FIM to predict the corresponding bias in the inferred values of a model's parameters $\delta \boldsymbol{\theta}$ caused by a waveform error $\Delta h$:
\begin{equation}
    \label{eq:cv}
    \delta \theta_i = (\Gamma^{-1})_{ij} \left\langle \partial_{\theta_j}h \mid \Delta h \right\rangle.
\end{equation}
One can think of this intuitively as a linear mapping that projects a change in signal space onto a corresponding change in the parameter space. 
This result can be applied to estimate calibration-induced systematic errors by considering the detector calibration error in an observed signal to be an unmodelled component of the signal that results in the waveform error $\Delta h = (\alpha-1)h$:
\begin{equation}
    \label{eq:cvbcalib}
    \delta \theta_i^{\mathrm{calib}} = (\Gamma^{-1})_{ij} \left\langle \partial_{\theta_j}h \mid (\alpha-1) h \right\rangle.
\end{equation}
Here, we estimate the calibration-induced systematic errors with \autoref{eq:cvbcalib} in two different ways.

First, we perform a numerical calculation using the full \texttt{KerrPostmerger} waveform model from \texttt{pyRing} directly.
We generate \texttt{KerrPostmerger} waveforms with the five most dominant modes turned on, as in \autoref{subsec:methods_pyRing}.
However, only the $(2,2)$ mode is included in the FIM; including additional modes results in a less well-conditioned FIM, increasing the numerical noise in the calculation.
This also ensures the CVB calculation is directly comparable to the corresponding \texttt{pyRing} results by mirroring the set-up used for that analysis.
All waveform derivatives needed to compute the FIM are computed numerically.
This would result in a $7 \times 7$ FIM in the parameters: $m_1$, $m_2$, $\chi_1$ and $\chi_2$, the masses and spins of the progenitors; $\iota$, the inclination; $D_\mathrm{L}$, luminosity distance, and $\phi_{22}$, the phase of the $(2,2)$ mode. 
The sky localisation is held constant as in the \texttt{pyRing} analysis; the polarisation angle $\psi$ is also held constant as it is near-degenerate with the phase $\phi_{22}$ and only enters the calculation through the antenna projection. 
To further ensure that the FIM is well-conditioned and minimise numerical noise in the final result, we reparametrise the \texttt{KerrPostmerger} waveform.
The luminosity distance, $D_\mathrm{L}$, is reparametrised as $\ln(D_\mathrm{L})$, the progenitor masses and spins are reparametrised as the remnant mass and spin, $M_\mathrm{f}$ and $\chi_\mathrm{f}$, used internally within the \texttt{KerrPostmerger} waveform~\cite{JimenezForteza_2026}, and the progenitor mass ratio and spin difference, $q = {m_2}/{m_1}$ and $\chi_{\mathrm{diff}} = \chi_1 - \chi_2$. 
In practice, applying \autoref{eq:cvbcalib} in this basis yields spurious and unphysically large changes to the parameter $\chi_{\mathrm{diff}}$; $\chi_{\mathrm{diff}}$ is poorly constrained by the data (an analysis would return the prior), leading to small corresponding FIM elements, which in turn corresponds to a large variance when the FIM is inverted.
For this reason, $\chi_{\mathrm{diff}}$ is excluded from the FIM.
This leaves a $6 \times 6$ FIM in the parameters $M_\mathrm{f}$, $\chi_\mathrm{f}$, $q$, $\ln(D_\mathrm{L})$, $\phi_{22}$ and $\iota$.
After applying \autoref{eq:cvbcalib} in this basis, we then convert the result to a corresponding shift to the $(2,2,0)$ QNM's frequency and damping time~\cite{Nagar_2020, Nagar_2020_non_spinning}.
This gives a result that is directly comparable to the \texttt{KerrPostmerger} \texttt{pyRing} results from \autoref{subsec:methods_pyRing}, at the expense of introducing numerical error into the calculation. 
We will refer to the results of this approach as \emph{Numerical CVB}.

The CVB formula, \autoref{eq:cvbcalib}, enables us to investigate how individual parts of the waveform are distorted by the calibration error in isolation; a natural next step to the above is to explore how the $(2,2,0)$ QNM interacts with a calibration error on its own.
We therefore repeat the above calculation, but as opposed to using the full \texttt{KerrPostmerger} waveform from \texttt{pyRing}, we instead use a simple damped-sinusoidal QNM waveform model,
\begin{equation}
    \label{eq:ds_qnm}
    h = h_{+} - ih_{\times} = A e^{i(\omega_{220}t + \phi) - \gamma_{220}t},
\end{equation}
where $\omega_{220}$ and $\gamma_{220}$ are the frequency and damping rate ($\gamma = {1}/{\tau}$) of the $(2,2,0)$ QNM, $A$ and $\phi$ are the amplitude and phase of the mode, and the time $t$ is measured relative to the QNM's start time at $t=0$. 
For $-2\tau_{220} \leq t < 0$, we apply a smooth Tukey turn-on factor to reduce the spectral leakage caused by the discontinuity at the start of the QNM~\cite{Harris_1978, McKechan_2010}.
Experimentation showed $2\tau_{220}$ to be a good trade-off between smoothing the start of the waveform and minimising the fraction of the waveform's SNR before $t=0$.
We compute a $4 \times 4$ FIM in the parameters $\omega_{220}$, $\tau_{220}$, $A$ and $\phi$.
Given that the start time is artificially well measured due to the sharp turn-on of the waveform, we exclude this parameter from the calculation~\cite{Mandel_2014}.
For each waveform, we calculate the true $\omega_{220}$ and $\tau_{220}$ using the QNM fits within \texttt{pyRing}, given remnant mass and spin estimates calculated using \texttt{NRSur3dq8Remnant} fits in \texttt{surfinBH}~\cite{Berti_2006, Varma_2019__NRSur, surfinBH}.
We then set $\phi = 0$ and $A = 10^{-21}$---experimentation with these parameters showed that the calculation results are insensitive to these parameters, allowing us to set them arbitrarily.

The simplicity of \autoref{eq:ds_qnm} enables its waveform derivatives to be calculated analytically, and results in a well-conditioned FIM. 
However, this approach assumes the signal is completely described by a single QNM; this enables us to isolate specifically how calibration errors distort a single QNM, but it does mean that its results are not directly comparable to the \texttt{pyRing} analysis with the \texttt{KerrPostmerger} model due to the inclusion of physics beyond just a single QNM. 
We will refer to the results of this calculation as \emph{QNM CVB}.


\subsection{Heuristic Calculation}
\label{subsec:methods_heuristic}

The FIM-based CVB calculations from \autoref{subsec:methods_cv_bias} enable us to predict how a given calibration error will distort a given ringdown signal.
However, although these numerically driven calculations are powerful predictive tools, they are opaque to physical interpretation and do not explain how the shape of the calibration error drives the distortion. 
Here, we complement our CVB calculations with a simple heuristic calculation which yields a closed-form analytic expression for the distortion of a single QNM's damping time and frequency by a detector calibration error. 
Consider the simple time-domain QNM waveform from \autoref{eq:ds_qnm}; Fourier transforming to the frequency domain gives 
\begin{equation}
    \label{eq:ds_qnm_fd}
    h(\omega) = \int^{\infty}_{0} h(t) e^{-i\omega t} \mathrm{d}t = \frac{A e^{i\phi}}{\gamma_{220} + i(\omega - \omega_{220})},
\end{equation}
where all symbols are as in \autoref{eq:ds_qnm}.
Now consider applying a calibration error to the waveform as
\begin{equation}
    \label{eq:cal_alpha}
    \alpha(\omega) = [1 + \delta \mathcal{A}(\omega)]e^{i \delta \phi(\omega)} \approx 1 + \delta \mathcal{A}(\omega) + i \delta \phi(\omega),
\end{equation}
where $\delta \mathcal{A}(\omega)$ and $\delta \phi(\omega)$ are frequency-dependent calibration errors with size $\ll 1$ as in \autoref{sec:calibration}.
Applying \autoref{eq:cal_alpha} to \autoref{eq:ds_qnm_fd} gives
\begin{equation}
    \label{eq:alpha_ds_qnm_fd}
    \alpha(\omega) h(\omega) \approx \frac{A e^{i\phi}}{ [\gamma_{220} + i(\omega - \omega_{220})] [1 - \delta \mathcal{A}(\omega) - i \delta \phi(\omega)] }.
\end{equation}
Suppose, as an ansatz, that this result can be approximated by a QNM with a shifted frequency and damping time,
\begin{equation}
    \label{eq:shift_ds_qnm_fd}
    \alpha(\omega) h(\omega) \approx \frac{A e^{i\phi}}{ (\gamma_{220} + \Delta \gamma_{220}) + i(\omega - (\omega_{220} + \Delta \omega_{220}))}.
\end{equation}
Equating terms between \autoref{eq:alpha_ds_qnm_fd} and \autoref{eq:shift_ds_qnm_fd} gives:
\begin{equation}
    \label{eq:sharkey_eq}
    \begin{aligned} 
    \Delta \omega_{220}(\omega) &= (\omega - \omega_{220})\delta \mathcal{A}(\omega) + \gamma_{220} \delta \phi(\omega) \\
     \Delta \gamma_{220}(\omega) &= (\omega - \omega_{220}) \delta \phi(\omega) - \gamma_{220} \delta \mathcal{A}(\omega).
    \end{aligned} 
\end{equation}
These approximations are frequency-dependent quantities, but we may obtain an expected overall bias by taking a signal-weighted average value integrated over frequency:
\begin{equation}
    \label{eq:sharkey_eq_nwip}
    \begin{aligned}
    \Delta \omega_{220} &=  \frac{\langle h(\omega) \Delta \omega_{220}(\omega) | h(\omega) \rangle}{\langle h(\omega) | h(\omega) \rangle} \\
     \Delta \gamma_{220} &= \frac{\langle h(\omega) \Delta \gamma_{220}(\omega) | h(\omega) \rangle}{\langle h(\omega) | h(\omega) \rangle},
    \end{aligned} 
\end{equation}
where we take $h(\omega)$ from \autoref{eq:ds_qnm_fd}.

If we consider a Taylor expansion of \autoref{eq:sharkey_eq} around $\omega_{220}$, odd terms will be suppressed by the integral in \autoref{eq:sharkey_eq_nwip}, meaning the resulting $\Delta \omega_{220}$ and $\Delta \gamma_{220}$ will be largely driven by the even terms in the expansion. 
Further, constant offset terms in $\delta \mathcal{A}$ and $\delta \phi$ will be absorbed by the QNM's amplitude and phase.
This suggests the distortion of a QNM's frequency and damping time by a calibration error is driven by the derivatives of the amplitude and phase calibration errors around the $(2,2,0)$ QNM's frequency.
Specifically, $\Delta \omega_{220}$ primarily couples to $\partial \delta \mathcal{A} / \partial \omega$ and $\partial^2 \delta \phi / \partial \omega^2$, whilst $\Delta \gamma_{220}$ primarily couples to $\partial \delta \phi / \partial \omega$ and $\partial^2 \delta \mathcal{A} / \partial \omega^2$.

This expression trades the precision of our numerical calculations for physical transparency by showing explicitly how the distortion depends on the amplitude and phase calibration errors, $\delta \mathcal{A}(\omega)$ and $\delta \phi(\omega)$, and the QNM's frequency and damping time. 
Our derivation uses several successive linear approximations and applies to a single QNM in isolation.
As such, \autoref{eq:sharkey_eq} should be considered order-of-magnitude estimates that approximate the dominant contribution to the mechanism by which calibration errors distort QNMs.
However, these simple assumptions enable us to perform a clean and intuitive calculation to arrive at a simple, closed-form prediction for the calibration-induced shift to a QNM's frequency and damping time.


\section{Exploring GW240925 and GW250207's Detector Calibration Errors}
\label{sec:test_case_results}

We apply the detector calibration errors from \autoref{fig:astro_calib_curves} to both LIGO detectors, then systematically explore how the bias in the inferred frequency and damping time of the $(2,2,0)$ QNM of a near-equal-mass aligned-spin waveform changes as the true frequency of the $(2,2,0)$ QNM varies. 
This enables us to probe how different features of the calibration errors from \autoref{fig:astro_calib_curves} interact with and distort the signal.


\subsection{Bayesian Inference with pyRing}
\label{subsec:test_case_results_pyRing}

\begin{figure}

    \includegraphics[width=\linewidth]{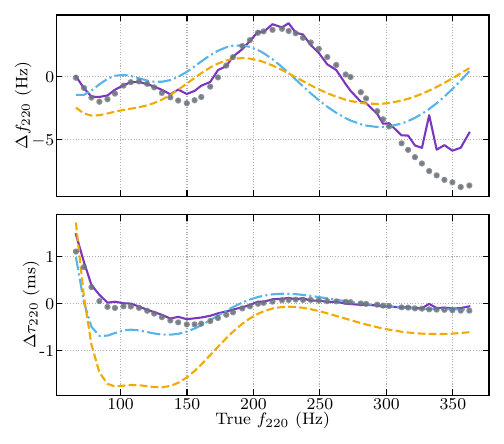}

    \includegraphics[width=\linewidth]{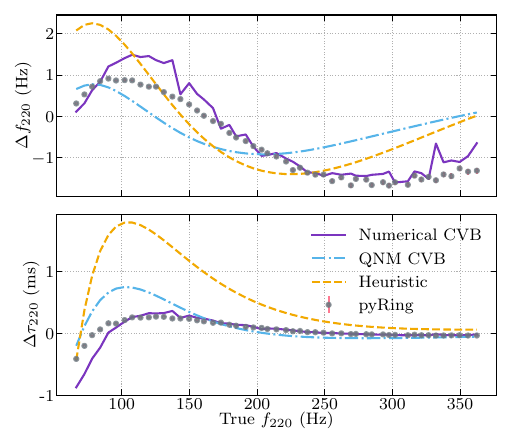}

    \caption{Shift in the mean inferred frequency and damping time of the $(2,2,0)$ QNM recovered by \texttt{pyRing} (grey) caused by a GW250207-like calibration error (top) and a GW240925-like calibration error (bottom). 
    We apply the calibration errors from \autoref{fig:astro_calib_curves} to both LIGO detectors, then inject the same near-equal-mass ringdown waveform, but with a rescaled total mass to rescale the $(2,2,0)$ QNM's frequency and a rescaled luminosity distance to keep the SNR constant at $50$. 
    The corresponding systematic biases predicted by our Numerical CVB calculation are shown by the solid purple line, with the equivalent QNM CVB biases shown by the blue dash-dotted line. The results of our heuristic calculation are shown by the dashed amber line.}
    
    \label{fig:both_test_case}
\end{figure}

The differences in the mean inferred frequency and damping time of the $(2,2,0)$ QNM, $\Delta f_{220}$ and $\Delta \tau_{220}$, recovered by \texttt{pyRing} with the \texttt{KerrPostmerger} model as a result of applying the GW250207-like calibration error from the top panel of \autoref{fig:astro_calib_curves} are shown in grey in the top two plots in \autoref{fig:both_test_case}. 
The root-mean-squared frequency deviation is $3.8\,\mathrm{Hz}$, and the maximum absolute frequency shift is $8.8\,\mathrm{Hz}$. 
Expressed as a fraction of the true $(2,2,0)$ QNM's frequency, this results in a root-mean-squared fractional frequency deviation of $1.4 \%$, and a maximum absolute relative frequency shift of $2.5 \%$.
For comparison, the mean standard deviation on measurements of the $(2,2,0)$ QNM's frequency from the GWTC-4.0 \texttt{pyRing} analysis was $\langle \sigma_{f} \rangle = 15\,\mathrm{Hz}$ (here, we refer to posteriors from \texttt{KerrPostmerger} higher-mode fits ran at their nominal start time)~\cite{gwtc4_tgr_iii, gwtc4_tgr_iii__data_release}.
As a fraction of the corresponding mean inferred $(2,2,0)$ QNM's frequency, this corresponds to a mean relative standard deviation of $\langle \sigma_{f} / f \rangle  = 7.4 \%$.
Similarly, the root-mean-squared damping time deviation is $0.26\,\mathrm{ms}$, and the maximum absolute damping time shift is $1.1\,\mathrm{ms}$. 
Expressed as a fraction of the true $(2,2,0)$ QNM's damping time, this results in a root-mean-squared fractional damping time deviation of $2.9 \%$, and a maximum absolute relative damping time shift of $6.1 \%$.
The mean standard deviation on measurements of the $(2,2,0)$ QNM's damping time from the GWTC-4.0 \texttt{pyRing} analysis was $\langle \sigma_{\tau} \rangle = 1.2\,\mathrm{ms}$.
As a fraction of the corresponding mean inferred $(2,2,0)$ QNM's damping time, this corresponds to a mean relative standard deviation of $\langle \sigma_{\tau} / \tau \rangle  = 17\%$.

The calibration-induced systematic errors in measurements of the $(2,2,0)$ QNM's frequency and damping time are smaller than, but of a comparable order to, the typical uncertainties in these parameters recovered by contemporary black hole spectroscopy analyses. 
However, as shown in \autoref{fig:mismatch_histogram}, the GW250207-like calibration error considered here is particularly extreme and not representative of a typical GW observation.
These results should hence be considered as an upper bound on the impact of detector calibration errors on black hole spectroscopy.

Turning to the less severe calibration error of GW240925, the differences in the mean inferred frequency and damping time of the $(2,2,0)$ QNM, $\Delta f_{220}$ and $\Delta \tau_{220}$, recovered by \texttt{pyRing} after applying the GW240925-like calibration error from the bottom panel of \autoref{fig:astro_calib_curves} are shown in grey in the bottom two plots in \autoref{fig:both_test_case}. 
The root-mean-squared frequency deviation is $1.1\,\mathrm{Hz}$, and the maximum absolute frequency shift is $1.7\,\mathrm{Hz}$. 
Expressed as a fraction of the true $(2,2,0)$ QNM frequency, this results in a root-mean-squared fractional frequency deviation of $0.54 \%$, and a maximum absolute relative frequency shift of $1.0 \%$.
Similarly, the root-mean-squared damping time deviation is $0.15\,\mathrm{ms}$, and the maximum absolute damping time shift is $0.41\,\mathrm{ms}$. 
Expressed as a fraction of the true $(2,2,0)$ QNM damping time, this results in a root-mean-squared fractional damping time deviation of $1.6 \%$, and a maximum absolute relative damping time shift of $2.9 \%$.
As expected, these calibration-induced biases are significantly smaller than those of the GW250207-like scenario.
Comparison to the corresponding uncertainties on the frequency and damping time of the $(2,2,0)$ QNM from the GWTC-4.0 \texttt{pyRing} analysis shows that these calibration-induced biases are roughly an order of magnitude smaller than the typical uncertainties on these parameters in contemporary black hole spectroscopy.

These results demonstrate that calibration-induced systematic errors are a subdominant source of error in contemporary black hole spectroscopy. 
But, more interestingly, there is a clear structure to the results shown in \autoref{fig:both_test_case}.
Furthermore, there seems to be a rough correspondence between the qualitative features of the detector calibration errors in \autoref{fig:astro_calib_curves} and the corresponding \texttt{pyRing} results.
For example, the GW250207-like amplitude detector calibration error has a double trough structure between roughly $100\,\mathrm{Hz}$ and $150\,\mathrm{Hz}$, and both the $\Delta f_{220}$ and $\Delta \tau_{220}$ curves in the corresponding \texttt{pyRing} results contain an analogous feature at the same location. 
This suggests detector calibration errors distort ringdown signals in a predictable way.
If we can understand what drives this distortion and predict it without running full Bayesian inference, we may be able to develop alternative methods to handle detector calibration errors in black hole spectroscopy without implementing computationally expensive marginalisation.

\subsection{Cutler--Vallisneri Bias}
\label{subsec:test_case_results_cv_bias}

The calibration-induced systematic errors in the frequency and damping time of the $(2,2,0)$ QNM predicted by our Numerical CVB calculation when applied to the GW250207-like detector calibration error from the top panel of \autoref{fig:astro_calib_curves} are shown by the solid purple line in the top two plots in \autoref{fig:both_test_case}.
They follow the \texttt{pyRing} results closely, suggesting that the Numerical CVB calculation successfully captures the same physics as the \texttt{pyRing} results.
This demonstrates that \autoref{eq:cvbcalib} is a viable underlying approach to calculating calibration-induced systematic biases. 
However, these results show evidence of numerical noise: that is the cause of both the spikes, and the divergence from the \texttt{pyRing} $\Delta f_{220}$ results above $300\,\mathrm{Hz}$.

The corresponding Numerical CVB predicted biases in the frequency and damping time of the $(2,2,0)$ QNM caused by the GW240925-like calibration error from the bottom panel of \autoref{fig:astro_calib_curves}, shown in purple in the bottom two plots in \autoref{fig:both_test_case}, further emphasise this.
The Numerical CVB results follow the \texttt{pyRing} results closely, but the discrepancies between the Numerical CVB and \texttt{pyRing} results are more significant than above due to numerical noise being more prevalent in relative terms.
The size of the waveform difference, $|(\alpha - 1)h|$, and the corresponding calibration-induced systematic errors are smaller than above, meaning the same underlying level of numerical noise contributes more here in relative terms.

Our Numerical CVB calculation enables us to predict calibration-induced systematic errors at a fraction of the computational cost of running full Bayesian inference. 
Every individual grey point in \autoref{fig:both_test_case} requires its own \texttt{pyRing} runs, each of which takes several hours of computing time; meanwhile each pair of purple curves took tens of minutes to produce. 
Despite some lingering numerical noise, our Numerical CVB calculation is able to accurately predict calibration-induced systematic errors.
A natural extension of our Numerical CVB calculations is to use the same framework to explore how the $(2,2,0)$ QNM is distorted by detector calibration errors in isolation with our QNM CVB framework.

The corresponding QNM CVB predicted biases in the frequency and damping time of the $(2,2,0)$ QNM caused by the GW250207-like calibration error from \autoref{fig:astro_calib_curves} are shown by the dash-dotted blue line in the top two plots in \autoref{fig:both_test_case}.
The QNM CVB calculation reproduces most of the qualitative features of the corresponding \texttt{pyRing} results. 
For example, it successfully recovers a smaller peak followed by a larger one in $\Delta f_{220}$ as the QNM frequency is increased from left to right, in addition to the bimodal trough in $\Delta \tau_{220}$ followed by a shoulder that tends to $\Delta \tau_{220} = 0$.
However, there are some regions in which the QNM CVB and \texttt{pyRing} results show different trends---such as the high-frequency end of the $\Delta f_{220}$ plot.
Even in the regions where the QNM CVB and \texttt{pyRing} results show similar trends, the QNM CVB results are often quantitatively inaccurate, only serving as rough estimates of the \texttt{pyRing} results.
This reflects the different physics captured by the two approaches: the QNM CVB calculation assumes a simple QNM waveform model, whereas the \texttt{pyRing KerrPostmerger} model goes beyond pure QNMs by including NR-calibrated phenomenological amplitude functions.

Similarly, the QNM CVB predicted biases in the frequency and damping time of the $(2,2,0)$ QNM caused by the GW240925-like calibration error from \autoref{fig:astro_calib_curves} are shown in blue in the bottom two plots in \autoref{fig:both_test_case}.
Although the qualitative agreement between \texttt{pyRing} and QNM CVB results appears closer than above, likely because the corresponding calibration error curve is smoother, the QNM CVB results again do not quantitatively follow the \texttt{pyRing} results exactly. 
However, the QNM CVB results do reproduce the major qualitative features of the \texttt{pyRing} results.

Although our QNM CVB calculations do not fully capture the physics of the \texttt{pyRing} results, they are not impacted by numerical noise to the same extent as our Numerical CVB calculations and yield smooth curves.
The fact that our QNM CVB calculation reproduces most of the qualitative features of the \texttt{pyRing} results shows that most of the calibration-induced systematic errors we see in \autoref{fig:both_test_case} can be thought of as the distortion of the $(2,2,0)$ QNM itself by the detector calibration error.
However, these results also highlight that the rest of the waveform should also be accounted for to make fully accurate predictions of calibration-induced systematic errors.


\subsection{Heuristic Calculation}
\label{subsec:test_case_results_heuristic}

The dashed amber line in the top two plots in \autoref{fig:both_test_case} shows the calibration-induced systematic error predicted by our heuristic calculation when applied to the GW250207-like calibration error from the top panel of \autoref{fig:astro_calib_curves}.
Our heuristic calculation is not intended to be quantitatively precise: it should be regarded as an order-of-magnitude estimate.
Nonetheless, it successfully recovers most of the qualitative features of the \texttt{pyRing} results, whilst also explaining with a simple closed form expression, \autoref{eq:sharkey_eq}, how the calibration-induced systematic error is driven. 
The results from applying the heuristic calculation to the GW240925-like calibration error from the bottom panel of \autoref{fig:astro_calib_curves}, shown in amber in the bottom two plots in \autoref{fig:both_test_case}, are analogous.
The heuristic calculation's results show the greatest qualitative resemblance to the QNM CVB results, reflecting that both of these methods assume a single damped sinusoid waveform model and thus capture similar physics.


\section{Detector Calibration Errors in GWTC-4.0}
\label{sec:gwtc4_results}

The previous section analysed two special-case detector calibration errors in detail---but what about a more typical scenario? 
Here, we investigate the impact of neglecting calibration errors on the \texttt{pyRing} analysis of GWTC-4.0~\cite{gwtc4_tgr_iii} by making waveform injections based on the maximum-likelihood inferred properties of the events from the GWTC-4.0 release and then measuring the impact of applying the corresponding maximum-likelihood calibration errors to them~\cite{gwtc4_open_data, gwtc4_into, gwtc4_methods, gwtc4_results, gwtc4_data_release}.


\subsection{Bayesian Inference with pyRing}
\label{subsec:gwtc4_results_pyRing}

\begin{figure}
    \centering
    \includegraphics[width=0.5\textwidth]{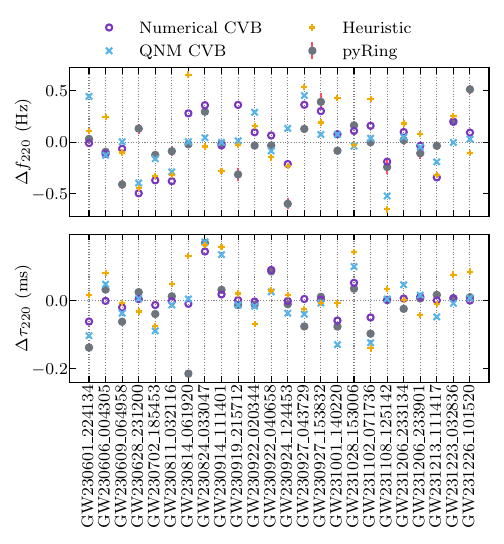}
    
    \caption{Shift in the mean inferred frequency and damping time of the $(2,2,0)$ QNM recovered by \texttt{pyRing} for \texttt{KerrPostmerger} injections based on the GWTC-4.0 \texttt{pyRing} analysis (filled grey circles). The corresponding Numerical CVB and QNM CVB predicted biases are shown as purple unfilled circles and blue crosses, respectively. Finally, the results of the heuristic calculation are shown as amber pluses.}
    
    \label{fig:gwtc4}
\end{figure}

The differences in the mean inferred frequency and damping time of GWTC-4.0-like events' $(2,2,0)$ QNM, $\Delta f_{220}$ and $\Delta \tau_{220}$, measured by \texttt{pyRing} with the \texttt{KerrPostmerger} model, caused by applying their maximum-likelihood calibration errors are shown in grey in \autoref{fig:gwtc4}.
The root-mean-squared frequency deviation is $0.24\,\mathrm{Hz}$, and the maximum absolute frequency shift is $0.60\, \mathrm{Hz}$.
Expressed as a fraction of the standard deviation of the $(2,2,0)$ QNM's frequency posterior from the GWTC-4.0 \texttt{pyRing} analysis, that gives a root-mean-squared frequency error of $0.04\sigma_f$, and a maximum frequency error of $0.14\sigma_f$ (where we again use posteriors from \texttt{KerrPostmerger} higher-mode fits ran at their nominal start time)~\cite{gwtc4_tgr_iii, gwtc4_tgr_iii__data_release}.
The root-mean-squared damping time deviation is $7.4 \times 10^{-2} \,\mathrm{ms}$, and the maximum absolute damping time shift is $0.21 \,\mathrm{ms}$.
Expressed as a fraction of the standard deviation of the $(2,2,0)$ QNM's damping time posterior from the GWTC-4.0 \texttt{pyRing} analysis, that gives a root-mean-squared damping time error of $0.05\sigma_{\tau}$, and a maximum damping time error of $0.14\sigma_{\tau}$.

The calibration-induced systematic errors measured here are on average over an order of magnitude smaller than the corresponding parameter posterior standard deviations measured in GWTC-4.0's \texttt{pyRing} analysis~\cite{gwtc4_tgr_iii}.
This confirms that calibration-induced systematic errors are a subdominant source of error in the \texttt{pyRing} analysis of GWTC-4.0~\cite{gwtc4_tgr_iii}.
Further, the \texttt{pyRing} results in \autoref{fig:gwtc4} are randomly scattered and do not show an overall tendency in either direction.
To that end, the SNR-weighted mean frequency bias is $0.10~\mathrm{Hz}$, while the SNR-weighted mean damping time bias is $-4.2 \times 10^{-3} \,\mathrm{ms}$.
This shows that, at the catalogue level, calibration-induced systematic errors tend to cancel out.

\subsection{Cutler--Vallisneri Bias}
\label{subsec:gwtc4_results_cv_bias}

Applying our Numerical CVB framework to the above waveform injections gives the purple unfilled circles in \autoref{fig:gwtc4}. 
The Numerical CVB results loosely follow the \texttt{pyRing} results, but show a noticeable scatter around them. 
This reflects the underlying numerical noise in the calculation, which is even more prevalent here than in \autoref{subsec:test_case_results_cv_bias} due to the calibration-induced systematic errors here being smaller than before, meaning the same underlying level of numerical noise contributes more in relative terms. 
As a metric to quantify the extent to which the Numerical CVB predictions follow the corresponding \texttt{pyRing} results, we use Spearman's rank correlation coefficient $r_s$ \cite{Spearman_1904, Schober_2018, Hauke_2011, DeWinter_2016}.
For $\Delta f_{220}$, $r_s = 0.50$, indicating a moderate correlation, whilst $r_s = 0.72$ for $\Delta \tau_{220}$, indicating a strong correlation.

The corresponding QNM CVB predictions are shown as blue crosses in \autoref{fig:gwtc4}.
For $\Delta f_{220}$, $r_s = 0.26$ between the \texttt{pyRing} and QNM CVB results, indicating a weak correlation; meanwhile, $r_s = 0.71$ for $\Delta \tau_{220}$, indicating a strong correlation. 
Although our QNM CVB framework is far less impacted by numerical noise, it does not fully capture the physics of the \texttt{pyRing} results.
As a result of this, the QNM CVB calculation performs worse than the Numerical CVB calculation---although the aforementioned correlation coefficients suggest the performance difference between these two approaches is small.
The Numerical CVB framework yields accurate but imprecise predictions, whilst the QNM CVB framework yields inaccurate but precise predictions. 
In both CVB calculations, the $\Delta \tau_{220}$ predictions are more strongly correlated with the \texttt{pyRing} results than the $\Delta f_{220}$ predictions.


\subsection{Heuristic Calculation}
\label{subsec:gwtc4_results_heuristic}

The corresponding calibration-induced systematic errors predicted by our heuristic calculation are shown in \autoref{fig:gwtc4} by the amber pluses. 
As expected, our heuristic calculation acts as an order-of-magnitude estimate of the true bias observed with \texttt{pyRing}.
For $\Delta f_{220}$, $r_s = 0.30$ between the \texttt{pyRing} and heuristic calculation results, indicating a weak correlation; meanwhile, $r_s = 0.47$ for $\Delta \tau_{220}$, indicating a moderate correlation. 
Although it proved a useful tool for understanding and interpreting the results shown in \autoref{sec:test_case_results}, the approximations in \autoref{subsec:methods_heuristic} are insufficiently accurate for real-world systematic error predictions. 
Its value instead lies in the physical interpretation it suggests for these results---i.e. that these calibration-induced systematic errors are driven by the derivatives of the amplitude and phase calibration errors around the frequency of the $(2,2,0)$ QNM.


\section{Discussion}
\label{sec:discussion}

We have investigated the effect of detector calibration errors on black hole spectroscopy in a realistic context using \texttt{pyRing} to examine bias in the inference of the $(2,2,0)$ QNM's damping time and frequency.
Historically, these have been the best-constrained parameters in black hole spectroscopy analyses, whilst many black hole spectroscopy analyses to date only include the $(2,2,0)$ QNM. 
Even where higher modes beyond the $(2,2,0)$ QNM and physics beyond QNMs are accounted for, the $(2,2,0)$ QNM still robustly remains the dominant component of a ringdown signal. 
Further, the \texttt{KerrPostmerger} \texttt{pyRing} fits considered here implicitly include physics beyond QNMs in their phenomenological mode amplitudes, whilst our CVB framework in \autoref{subsec:methods_cv_bias} and heuristic calculation in \autoref{subsec:methods_heuristic} can be readily applied to any QNM.
Hence, we expect our findings to generalise to future black hole spectroscopy analyses accounting for additional signal components beyond what we consider here.

Our hierarchy of increasingly simplified models enables us to build a layered understanding of how ringdown signals are distorted by calibration errors.
Our Numerical CVB framework uses the \texttt{pyRing} \texttt{KerrPostmerger} waveform itself to numerically predict how a given detector calibration error will bias the inference of a given ringdown signal.
This framework is able to make accurate, but imprecise predictions: it successfully captures the underlying physics and reproduces our \texttt{pyRing} observations, at the expense of introducing a notable numerical error into its predictions. 
Our QNM CVB framework simplifies this by predicting how a single damped-sinusoid $(2,2,0)$ QNM is distorted by a detector calibration error on its own.
This approach produces numerically stable predictions with similar qualitative features to our \texttt{pyRing} observations, at the expense of reduced accuracy.
This suggests that most of the distortion we see can be attributed to the distortion of the $(2,2,0)$ QNM itself by the detector calibration error, but highlights that the rest of the waveform must also be accounted for to make fully accurate calibration-induced systematic error predictions. 
Our heuristic calculation is a further simplification that enables us to derive a simple, closed-form expression that reproduces the main qualitative features from our \texttt{pyRing} results, reflecting that it successfully captures the dominant contribution to the underlying physics.
Our heuristic calculation suggests calibration-induced systematic errors are driven by the derivatives of the amplitude and phase calibration errors around the $(2,2,0)$ QNM's frequency.

Given that calibration-induced errors in QNM measurements are small, we rescaled the luminosity distance of all the waveform injections considered in \autoref{sec:test_case_results} and \autoref{sec:gwtc4_results} to increase their ringdown SNR to $50$.
This enabled us to precisely measure calibration-induced systematic errors in QNM frequencies and damping times at the sub-$1\%$ level.
Although these SNRs are artificially large---the loudest GW detected to date, GW250114, had a ringdown SNR of $\sim40$ \cite{gw250114__follow_up_bh_spec, GW250114__testing_hawkings_area_law}---systematic errors, unlike statistical errors, are independent of the signal's SNR.
Moreover, rescaling a waveform's luminosity distance preserves the relative contributions to the network SNR from each detector in a detector network, meaning the results presented in \autoref{sec:gwtc4_results} will still be representative of the calibration-induced systematic errors present in the GWTC-4.0 \texttt{pyRing} analysis despite their rescaled SNRs.

In \autoref{sec:test_case_results}, we applied the same calibration errors from \autoref{fig:astro_calib_curves} to both LIGO detectors.
This enabled us to isolate and investigate the impact of specific features of these calibration errors.
From \autoref{eq:cvbcalib} and \autoref{eq:sharkey_eq}, this will increase the size of the resulting calibration-induced systematic errors by a factor of $\approx 2$ compared to the case in which the calibration errors from \autoref{fig:astro_calib_curves} are applied to one detector and the other is perfectly calibrated. 
In general, each detector in a detector network will have an independent calibration error.
This can lead to the systematic error contributions from each detector's calibration error having different signs, which, in turn, means that the calibration-induced systematic error contributions from each detector in the network can partially cancel one another out. 
This destructive interference of calibration-induced systematic error contributions from independently calibrated detectors explains why the calibration-induced systematic errors in \autoref{sec:gwtc4_results} are significantly smaller than those in \autoref{sec:test_case_results}.
As the number of independently calibrated detectors in the detector network increases, the impact of calibration errors on parameters inferred from the resulting strain measurements should decrease.

Throughout this work, we have focused on exploring the systematic bias arising from applying known detector calibration errors to a signal; this enabled us to build an understanding of the underlying physics by which detector calibration errors distort QNMs and predict the systematic error caused by a given detector calibration error. 
In practice, the calibration error associated with a measured strain is itself uncertain, and detector calibration procedures output an envelope of possible calibration errors. 
Detector calibration errors will therefore, in general, manifest as sources of both systematic and statistical error in QNM measurements.
Although we have neglected the effects of calibration envelope uncertainty here, building an understanding of how calibration envelope uncertainty affects QNM measurements first requires an understanding of how individual calibration errors within the envelope affect a measurement. 
If we can predict how a given detector calibration error within an envelope biases the measurement of a QNM, we can then predict the spread of systematic biases across the calibration curves within that envelope.
The work presented here can hence be extended to account for detector calibration envelope uncertainty, which we leave to future work.


\section{Conclusion}
\label{sec:conclusion}

Detector calibration errors are a largely neglected source of systematic error in black hole spectroscopy. 
Here, we systematically explored how both an extreme GW250207-like and a realistic worst-case-scenario GW240925-like detector calibration error distort measurements of the $(2,2,0)$ QNM. 
We swept an otherwise identical ringdown-only waveform across each detector calibration error in frequency and measured the resulting biases in the inferred frequency and damping time of the $(2,2,0)$ mode, $\Delta f_{220}$ and $\Delta \tau_{220}$, with \texttt{pyRing}.
We found a clear structure in $\Delta f_{220}$ and $\Delta \tau_{220}$ that resembled the qualitative features of the corresponding amplitude and phase calibration errors.
We then developed a hierarchy of increasingly simplified models that enable us to predict how a given detector calibration error will distort a ringdown signal without running computationally expensive Bayesian inference, thereby allowing us to understand what drives the resulting systematic errors. 
Calibration-induced systematic errors in inferred QNM frequencies and damping times are driven by the derivatives of the amplitude and phase calibration errors around the $(2,2,0)$ QNM's frequency; most of the systematic error can be attributed to the distortion of the $(2,2,0)$ QNM itself, but the rest of the waveform beyond the $(2,2,0)$ QNM must be accounted for to make accurate calibration-induced systematic error predictions.

We then explored the impact of neglecting calibration errors on the \texttt{pyRing} analysis of GWTC-4.0 \cite{gwtc4_tgr_iii} and found the resulting systematic errors in the measurements of the frequency and damping time of the $(2,2,0)$ QNM to be typically smaller than $0.1\sigma$.
We also found that, at the catalogue level, the calibration-induced systematic errors in individual measurements tend to cancel out rather than compound---one can think of this like summing over the steps of a random walk. 
This confirms that detector calibration errors are a subdominant source of error in contemporary black hole spectroscopy analyses and suggests that, assuming current detector calibration accuracy requirements, an order-of-magnitude increase in SNR would be required before calibration-induced systematic errors in QNM measurements become comparable to the statistical errors associated with detector noise.

Black hole spectroscopy offers a unique experimental probe of strong-field gravity. 
As detector sensitivity improves and our understanding of the ringdown matures, increasingly subtle features of the signal---additional QNMs, non-linear effects, and potential deviations from the Kerr solution---will become resolvable. 
However, the same gains in statistical precision will elevate currently subdominant systematic errors, such as the impact of detector calibration errors, to a potentially significant level. 
Understanding how these errors distort the ringdown is a prerequisite to accounting for them.
Frameworks such as those developed here offer a route towards mitigating calibration-induced biases analytically, without the computational expense of full marginalisation.


\section*{Data Availability}

The results from the analysis presented in \autoref{sec:test_case_results} and \autoref{sec:gwtc4_results} are available on Zenodo~\cite{MyDataRelease}, whilst the accompanying Python code is available on GitHub~\cite{MyCode}.
This work makes use of publicly released LIGO--Virgo--KAGRA data products, including the GWTC-4.0 data release~\cite{gwtc4_data_release} and posteriors from the GWTC-4.0 \texttt{pyRing} analysis~\cite{gwtc4_tgr_iii__data_release}.


\begin{acknowledgments}

We are grateful to Ling Sun, Gregorio Carullo, Nicola Franchini, Vasco Gennari, Qian Hu, and Michael Williams for helpful advice. 
This work made extensive use of the \texttt{pyRing} software~\cite{pyring_code}.
This work also uses \texttt{bilby}~\cite{bilby}, \texttt{gwpy}~\cite{gwpy}, \texttt{LALSuite}~\cite{lalsuite, lal_python}, and \texttt{surfinBH}~\cite{surfinBH}.
JV and CPLB are partially supported by STFC grant UKRI2487.
The analyses presented in this paper were run on the computing resources at the Institute for Gravitational Research at the University of Glasgow. 
This research has made use of data or software obtained from the Gravitational Wave Open Science Center (gwosc.org), a service of the LIGO Scientific Collaboration, the Virgo Collaboration, and KAGRA. This material is based upon work supported by NSF's LIGO Laboratory which is a major facility fully funded by the National Science Foundation, as well as the Science and Technology Facilities Council (STFC) of the United Kingdom, the Max-Planck-Society (MPS), and the State of Niedersachsen/Germany for support of the construction of Advanced LIGO and construction and operation of the GEO600 detector. Additional support for Advanced LIGO was provided by the Australian Research Council. Virgo is funded, through the European Gravitational Observatory (EGO), by the French Centre National de Recherche Scientifique (CNRS), the Italian Istituto Nazionale di Fisica Nucleare (INFN) and the Dutch Nikhef, with contributions by institutions from Belgium, Germany, Greece, Hungary, Ireland, Japan, Monaco, Poland, Portugal, Spain. KAGRA is supported by Ministry of Education, Culture, Sports, Science and Technology (MEXT), Japan Society for the Promotion of Science (JSPS) in Japan; National Research Foundation (NRF) and Ministry of Science and ICT (MSIT) in Korea; Academia Sinica (AS) and National Science and Technology Council (NSTC) in Taiwan.

\vspace{0pt plus 1fill}
\end{acknowledgments}


\bibliography{bibliography.bib}

\end{document}